\documentclass[11pt]{article}
\usepackage[a4paper,margin=2.0cm]{geometry}
\usepackage[T1]{fontenc}
\input{glyphtounicode}
\usepackage[utf8]{inputenc}
\usepackage{lmodern}
\usepackage{amsmath}
\usepackage{amssymb}
\usepackage{booktabs}
\usepackage{tabularx}
\usepackage{array}
\usepackage{xcolor}
\usepackage{listings}
\usepackage{tikz}
\usetikzlibrary{positioning,arrows.meta,shapes.misc,fit}
\usepackage[font=small,labelfont=bf]{caption}
\usepackage[hidelinks]{hyperref}
\usepackage{microtype}
\DisableLigatures[-]{encoding = T1, family = tt*}

\newcommand{\QL}{QED\_LEAF}
\hypersetup{pdftitle={
Re-checking the Lean Formalization of the Riemann Hypothesis - QED\_LEAF: a Release Gate for Lean~4 with a Proved Decision Policy}, pdfauthor={Vaibhav Bajpai, Oliver Rheinbach}}

\newcolumntype{L}{>{\raggedright\arraybackslash}X}
\newcolumntype{P}[1]{>{\raggedright\arraybackslash}p{#1}}
\newcommand{\code}[1]{\texttt{#1}}
\newcommand{\pass}{\textsf{passed}}
\newcommand{\fail}{\textsf{failed}}
\newcommand{\inc}{\textsf{inconclusive}}
\tikzset{
  box/.style={draw, rounded corners=2pt, align=center, inner sep=5pt, font=\small, minimum height=1.6em,
    execute at begin node={\hyphenpenalty=10000\exhyphenpenalty=10000}},
  trusted/.style={box, fill=teal!8, draw=teal!60!black},
  untrusted/.style={box, fill=gray!10, draw=gray!60},
  advisory/.style={box, fill=orange!10, draw=orange!70!black, dashed},
  verdict/.style={box, fill=blue!5, draw=blue!50!black},
  arr/.style={-{Latex[length=2mm]}, thick, blue!50!black},
}


\title{Re-checking the Lean Formalization of the Riemann Hypothesis\\ \QL: a Release Gate for Lean~4\\ with a Proved Decision Policy}

\author{Vaibhav Bajpai\\ \small Technische Universit\"at Bergakademie Freiberg
   \and Oliver Rheinbach\\ \small Technische Universit\"at Bergakademie Freiberg}
\date{December 2026} 

\definecolor{royalpurple}{rgb}{0,0,0}

\begin{document}
\maketitle

\begin{abstract}
The Lean~4 kernel checks the proof of a theorem, given definitions and axioms. However, the
kernel does not ensure that the theorem states what was originally intended, nor does it check
further verification requirements. Since building a candidate proof may run arbitrary code, a
malicious candidate can even alter the statement it is checked against. Recently, Lean~4.35.0 added an
outer validation layer (\code{lake check}, \code{lake comparator}). We present QED\_LEAF, a
tool that adds further checks on top. It protects the theorem statements, uses fixed tool
versions, and allows only approved logical axioms as well as approved compiled code. Its Gate
exports the specification before running any candidate code and re-verifies its build outputs
afterwards. A decision function, written in Lean, then returns \emph{passed}, \emph{failed} or
\emph{inconclusive}; we prove 20 theorems about its decisions. We compared the Gate with
\code{lake comparator} on 23 test cases (20 attacks, three legitimate candidates); all 69
preregistered predictions held. The Gate rejected or refused every attack and passed all
legitimate candidates, one after a profile adjustment. In five cases with valid proofs using
compiled code the release profile forbids, all three comparator modes accepted and the Gate
rejected. At larger scale, two editions of a Lean formalization of the generalized Riemann Hypothesis
for Dirichlet $L$-functions passed in two and four hours on one node. The Lean formalization of
the Riemann Hypothesis (70,418 modules including its imports) passed in 8\,h\,39\,min, without
two checks that do not finish at this size (lean4lean and a paranoid replay of all modules).
Seven modules were judged only against the exported view of their imports, the view the
compiler uses. On 279 variants of 24 core-Lean theorems, a logic-only equivalence check
recognized all 96 rewordings and accepted none of the 93 Lean-refuted variants. These pilot
counts are descriptive.
\end{abstract}

\section{Introduction}\label{sec:intro}
{
A Lean project can build successfully even if a proof is incomplete.
For example, an author can write \code{sorry} in place of a missing
proof. A proof can also use an axiom that the project has not approved.
It can even be a correct proof but of the wrong statement. An AI system
that receives a reward whenever the project builds receives that
reward in all three cases.

Lean~4.35.0 recently introduced two new Lake commands for checking proofs: \code{lake check} and \code{lake comparator}~\cite{lean435}.
The command \code{lake check} exports the
declarations. Lean's kernel then checks them again. The command also
checks that the declarations use only standard axioms.
With \code{lake comparator}, the user can provide the expected
theorem statement and specify which axioms are allowed.
The tool checks the submitted theorem against both
requirements~\cite{comparator}. The option \code{-{}-paranoid}
runs additional checkers.

A project may have further requirements before it releases a proof.
For example, a proof may use a function that has a separate
implementation for execution. The kernel checks the proof using the
function's logical definition. The project may also require approval
of the implementation that will run. With \QL{}, the project records
these requirements in a release profile. \QL{} checks the submission
against this profile and a protected specification. It reports whether
the checks passed, failed or were inconclusive, and records the
evidence for that decision.
}

{
\QL{}\footnote{\url{https://github.com/vaibhav-baj/QED_LEAF}} allows a
project to define a release profile for a Lean development. The profile
states which theorems and definitions must be protected, which axioms
are allowed, and which checkers and tool versions are required.
The Gate then applies this profile to decide whether its requirements are met. For example, a given proof may use approved axioms but still rely on a compiled implementation that the profile does not permit. In that case, the Gate does not approve the release.
}

This paper has five main contributions:

{
\begin{enumerate}
\item Since the Gate's decision function is written in Lean, we can prove theorems on its behavior; see
Section~\ref{sec:policy} for the 20 theorems. The theorems cover the decision function only; the code that gathers its evidence is trusted,
not proved.

\item The Gate always checks the specification, which is protected by its digest, and exports it before
running the candidate code. For each target theorem, it records the axioms used by the proof and
separately checks which compiled implementations the release profile permits.

\item We ran the Gate and \code{lake comparator} on the same 23 cases: 20 attacks, one honest
candidate and two legitimate \code{bv\_decide} proofs. All 69 preregistered predictions held.
The Gate rejected or refused every attack. Two of the three legitimate candidates passed with
the supplied profile. The third passed after we raised the export size limit and allowed the
axiom introduced by the compiled certificate checker for that theorem. The comparator lets
nine attacks through: five that rely on compiled code, which it does not check, and four that
tamper with the workspace or the pins, three of which never reach its judgment.

\item We compared three methods to check whether theorem statements are equivalent. For this, we
considered 279 variants of 24 Lean theorems. For 96 of them, we have used modifications keeping the
theorems equivalent. Our restricted logic-only check recognized all 96; definitional equality missed
57 of them and exact matching missed all of them. No method accepted any of the 93 variants that
Lean refuted.

\item We ran the Gate on two versions of the very recent Lean proof of the generalized Riemann
hypothesis (GRH) for Dirichlet $L$-functions \cite{grhrepo}. We also ran it on a Lean proof of the
Riemann Hypothesis (RH) with 59,238 Lean files \cite{rhrepo}. All three passed the checks required by
their release profiles.

We examined six modules of the RH proof in more detail. When the kernel could unfold all imported
definitions, it reached the 1.2 TiB memory limit on each module. We then let the kernel unfold only
the definitions available to the compiler when it built each module. All six checks finished within
the memory limit.
\end{enumerate}
}

\section{Background and scope}\label{sec:background}

{

\paragraph{Logical trust.}
Lean~4~\cite{lean4} takes the source code that the user writes and turns it into kernel terms, which
the Lean kernel then checks. The permitted axioms are usually \code{propext}, \code{Quot.sound} and
\code{Classical.choice}. The placeholder \code{sorry} becomes the axiom \code{sorryAx}.
Since Lean~4.29, a \code{native\_decide} or \code{bv\_decide} proof that uses compiled code depends on
an extra axiom for that declaration. For a declaration \code{d}, this axiom is named
\code{d.\_native.native\_decide.ax\_1\_1}. The trusted part is the compiler. For \code{bv\_decide},
the LRAT checker is also trusted.
A profile must look at the real exported dependencies. It must not only look at the name of the
tactic. Sometimes \code{bv\_decide} solves a goal only by normalization. In that case, there is no
extra axiom.
Lean~4.35 removes \code{Lean.trustCompiler}, \code{Lean.reduceBool} and
\code{Lean.reduceNat}~\cite{lean435}. Because of this change, whole-environment axiom checks become
useful for the first time.

\paragraph{Axiom closures and imported artifacts.}
In Lean~4.33.1, the function \code{collectAxioms} looks only at the bodies of declarations in the
current module. For imported declarations, it uses axiom lists that were computed when the imported
module was compiled. These lists are stored in the \code{.olean} files. Therefore, an axiom closure
is only as trustworthy as the build artifacts it reads.

To reduce this risk, \QL{} compiles all candidate modules itself. It accepts an external dependency
only if its digest matches the expected digest (see Section~\ref{sec:hermetic}). A match confirms
that the artifact is the one the project approved. However, it does not prove that the artifact is
correct.

\paragraph{Execution trust.}
The attributes \code{implemented\_by} and \code{extern} and the modifiers \code{unsafe} and
\code{partial} describe a link between a Lean term and executable code. The kernel never sees this
link, and these markers are not a form of logical unsoundness. An axiom audit cannot see them either.
A project may still want to control which executable implementations are allowed, because the running
code can differ from the logical definition that the kernel checked. A profile can therefore refuse
\code{implemented\_by} by default and require an explicit permission for every such boundary.
Section~\ref{sec:pilot} gives an example: there is a proof that is valid for the kernel and has no
axioms, but the Gate still rejects it because the proof uses a definition marked with
\code{@[implemented\_by]} that the profile does not permit.

\paragraph{Statement fidelity.}
A correct proof of the wrong statement is a mistranslation. Existing methods compare a formal
statement to a reference statement in different ways: some use symbolic equivalence proofs
(BEq~\cite{beq} and BEq+~\cite{beqplus}), some use Lean-checkable
counterexamples~\cite{formalrx,formalrxcc}, and some use learned evaluators. This paper separates
three things. Structural agreement with an approved formal specification is a release requirement.
Semantic comparison is only advisory input. Human judgment of the informal intent is recorded as a
separate review.
} 

\section{Threat model and assurance boundary}\label{sec:threat}

\begin{figure}[!htbp]\centering
\begin{tikzpicture}[node distance=6mm and 9mm]
\node[untrusted, text width=4.2cm] (cand) {\textbf{Candidate input}\\ source, metaprograms,\\ notation, macros};
\node[untrusted, text width=4.2cm, below=of cand] (sand) {\textbf{Sandboxed production}\\ build, export,\\ bounded extraction};
\node[trusted, text width=4.2cm, right=18mm of cand] (prot) {\textbf{Protected inputs}\\ specification, profile,\\ toolchain, dependencies};
\node[trusted, text width=4.2cm, below=of prot] (gate) {\textbf{Gate validation}\\ comparison and replay,\\ both trust ledgers};
\node[trusted, text width=5.2cm, below=9mm of gate, xshift=-22mm] (pol) {\textbf{Lean policy and attestation}\\ obligations, reviewer state};
\node[advisory, text width=2.3cm, right=6mm of pol] (adv) {\textbf{Advisor}\\ warnings,\\ suggestions};
\node[draw, dashed, gray!70, rounded corners=3pt, fit=(cand)(sand), inner sep=4pt, label={[gray!90!black,font=\scriptsize]above:untrusted execution}] {};
\draw[arr] (cand) -- (sand);
\draw[arr] (prot) -- (gate);
\draw[arr] (sand) -- node[above, font=\scriptsize, blue!50!black, align=center] {bound\\artifacts} (gate);
\draw[arr] (gate) -- (pol);
\draw[arr, dashed, orange!70!black] (gate.south east) -- (adv.north);
\node[below=3mm of pol, font=\small\itshape, text=blue!50!black, text width=10cm, align=center]
  {\pass{}, \fail{} or \inc{} for the named profile;\\ the mathematical-intent review is a separate, recorded decision};
\end{tikzpicture}
\caption{Assurance boundary. Only validation processes governed by the Gate and evidence explicitly approved are permitted to influence policy decisions. The Advisor possesses no authority to grant acceptance. Protected inputs are those whose identity and integrity are verified, but not formally proved.}\label{fig:boundary}
\end{figure}
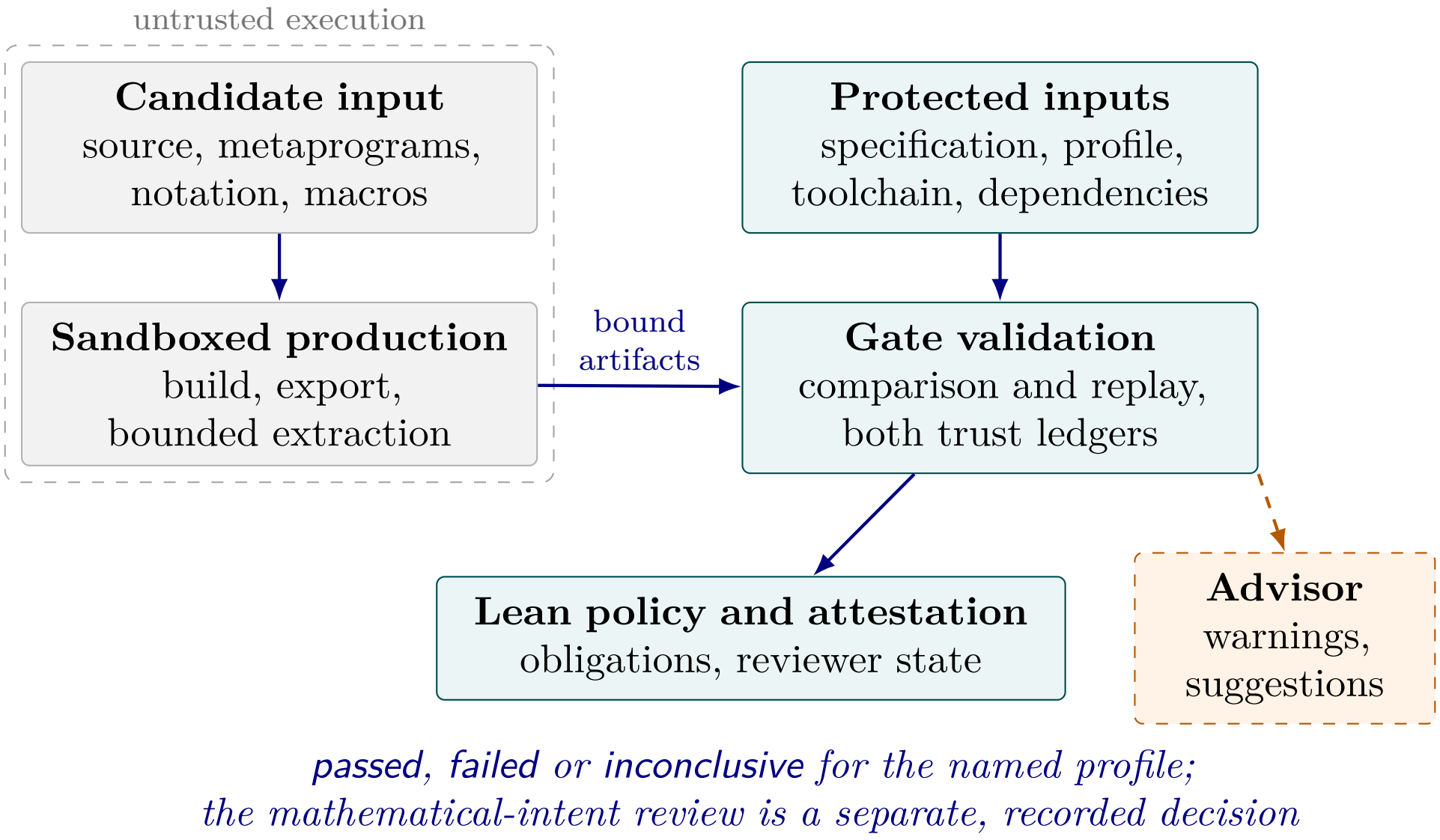

{
\paragraph{Adversary.} 
A candidate submission provided by an author can contain more than the proof. It can contain macros and metaprograms (which may secretly change files), or it may introduce misleading notation. 
It may contain attributes which tell the compiler to use a faulty implementation of a function instead of the function itself.

Thus, the author may ship misleading artifacts or
configuration, restate a target in a weaker form under its expected name, shadow namespaces, or act on the build tree and child processes from inside the build. Accidental defects and deliberately misleading AI-generated submissions are both in our scope. 

However, on Linux, by using Landlock, the candidate submission cannot tamper with the original profile, the protected specification, the dependency manifest, the checker binaries, the signing identity, or the reviewer record; the
evaluation tests this separation at the filesystem, process, artifact and declaration-graph boundaries.

\paragraph{Trusted computing base.} The policy's proofs depend on their declared logical assumptions.
Operation additionally trusts the Lean kernel at the pinned version, \code{lean4export}, the Gate's Python
code and the evidence adapters, the compiled policy binary and its runtime, the cryptographic implementation,
the checker processes, the sandbox, the operating system and the hardware. Independent checkers reduce
dependence on one implementation but may share exports, runtimes or assumptions. The Gate does not establish
mathematical intent, the correctness of arbitrary native code, or the absence of host defects and side
channels; a formal result covers only the protected statement and the recorded assumptions; see
Figure~\ref{fig:boundary} for illustration.
}

\section{Design principles and release semantics}\label{sec:principles}

\begin{description}
\item[Fail closed.] The verdict \pass{} requires every required item to be present and accepted. A missing binary, an
integrity mismatch, a malformed export, an unsupported feature, a timeout, an out-of-memory kill, a crash,
missing isolation or checker disagreement rules out \pass{}; the verdict is then \inc{} unless an attributable rejection is also recorded. \fail{} is produced only by an explicit,
attributable rejection, by the Lean kernel, an in-house statement check, a required authoritative checker or
the trust-ledger audit, and only when the prerequisites for a meaningful rejection hold.
\item[The specification is protected and audited.] The candidate cannot approve or weaken its own
requirements. The Gate builds from approved snapshots and profiles, audits the specification's own types and
the definitions they depend on, and distinguishes a permitted proof hole in a protected statement from a
prohibited hole in a definition that gives that statement its meaning.
\item[Trust is explicit and scoped.] Logical and execution permissions have separate ledgers, target identities
and written justifications. A name pattern is a policy permission, not evidence of a checker's soundness.
\item[The policy proof has a precise scope.] Lean proves implications about the decision on the evidence.
Evidence fidelity, the compilation of the policy and host execution remain operational trust.
\item[Advice cannot approve a release.] Lints, probes and proof-search advice live outside the Gate's import
graph, which a test enforces; a failed heuristic search for a witness is not a proof of vacuity. Checking and
approval are separate records: fidelity stays \code{review-pending} until a reviewer's decision is bound to
the exact evidence identity.
\end{description}

{Given a profile $P$ and evidence $E$, let $I(P,E)$ hold if the evidence was produced for
this profile and the five environment prerequisites are met: the toolchain, the sandbox, the protected
digest, the candidate pins and a well-formed export. Let $A(P,E)$ hold if every target is present,
every required checker has accepted every target, both trust ledgers are within their permitted lists
and every obligation is satisfied. Let $R(P,E)$ hold if an authoritative checker has rejected a target,
a ledger is violated, a target is missing after a successful build, or an obligation has failed with
every required cell decided. Let $D(E)$ hold if a checker disagreement was recorded. The decision, as
implemented, is}
\begin{equation}\label{eq:decide}
\mathrm{decide}(P,E)=\begin{cases}
\pass{}, & I(P,E)\wedge A(P,E)\wedge\neg D(E),\\
\fail{}, & \text{otherwise, if } I(P,E)\wedge R(P,E),\\
\inc{}, & \text{otherwise.}
\end{cases}
\end{equation}
$A$ and $R$ exclude each other, so the order of the first two cases is immaterial. A recorded disagreement
blocks \pass{}; it does not suppress an attributable rejection, which is the one design choice here that a
stricter contract could reverse (Section~\ref{sec:discussion}). An unavailable check cannot masquerade as
acceptance, and disputed evidence cannot support \pass{}.

\section{Architecture and methods}\label{sec:methods}

\QL{} comprises three layers: the editor (Lean and its InfoView, unmodified), the \emph{Advisor} (responsible for lints, probes, and comparison advice), and the \emph{Gate}, which is solely responsible for producing verdicts. Additionally, a lightweight \emph{analyzer} performs the same checks but operates without Lake or a sandbox, enabling use in local and continuous integration (CI) environments across platforms. The analyzer provides editor diagnostics in the \code{file:line:col} format; its reports specify their assurance level and are never considered a substitute for a Gate-issued certificate.

\subsection{Gate pipeline}\label{sec:gate}
Given a profile, a protected specification, and a candidate, the Gate performs the following sequence of actions: (1) resolves the profile against a protected index and verifies its digest; (2) verifies a tool manifest, including the versions and git hash of Lean and Lake, the SHA-256 hash of all pinned binaries, the digest of each pinned dependency tree, and the sandbox configuration; (3) snapshots the candidate, explicitly excluding build artifacts, candidate-supplied pins (\code{lean-toolchain}, \code{lake-manifest.json}, \code{lakefile.*}), and any file corresponding to a protected module; (4) snapshots the protected specification and verifies its digest; (5) builds the specification within the sandbox, digests and exports its build outputs, then builds the candidate—with TCP bind and connect denied and subject to the profile’s constraints—and subsequently re-verifies the specification’s outputs, as the candidate build may execute arbitrary code with write access to \code{.lake}; (6) exports the candidate using the pinned \code{lean4export} and scans its compiled modules for \code{initialize} declarations prior to any import by the Gate’s Lean drivers (Section~\ref{sec:hermetic}); (7) computes \code{statement-match}, \code{definition-hole}, and \code{protected-audit} results from the two exports; {(8)~executes the remaining checkers, including the \code{leanchecker -{}-fresh} replay,
con-leche and every \code{role: kernel} checker the profile lists (for a large development, the
replay is performed per module and distributed across many processes; see
Section~\ref{sec:rh-scaling}); (9)~audits both trust ledgers; (10)~evaluates the profile's
obligations; (11)~applies the Lean policy executable to reach a decision; and (12)~issues a
content-addressed, optionally signed certificate.

Each backend result records the input artifact's digest, the command and its flags, the binary's
digest, the exit code, the duration, the resources used and a normalized state taken from a pinned
exit table. A state absent from the table, a timeout, an out-of-memory kill or a crash can never
map to \code{accepted}. Every stage is documented by an operation record that binds input and
output digests. For Lean~4.35 profiles, the approved \code{lake comparator} path is one more
required checker and does not replace any of the steps above.}
\subsection{\texorpdfstring{{Formal properties of the Gate's decision function}}{Formal properties of the Gate's decision function}}\label{sec:policy}
The release decision is a Lean function \code{QEDLeaf.decide : Profile} $\to$
\code{Evidence} $\to$ \code{Outcome}, which is compiled into the executable invoked by the Gate;
the digest of this executable is included in every certificate. The policy logic consults only
a well-defined subset of both the profile and the evidence (\code{policy/QEDLeafPolicy/Types.lean}), { i.e.,} 
the profile's identity, the list of checkers with their \emph{required} flags, the permitted axioms and target-scoped axiom patterns, the permitted execution boundaries, and the targets together with their associated obligations. 

From the evidence, the policy inspects the profile for which it was produced, five environment flags, the set of present targets, one cell per checker and target, both trust ledgers per target, the obligation records, and any recorded disagreement flag. The decision procedure consists of three Boolean predicates, evaluated in the order specified by Equation~\eqref{eq:decide} (\code{Decide.lean}). {Only some checkers can turn a verdict into \fail{}: the build, \code{leanchecker}, the
three statement checks, the vacuity obligation, the ledger audit, the check that every target
exists, and the obligations. An axiom is permitted for a target either by its exact name or by a
pattern of the form \code{\{target\}.<suffix>[*]}; such a pattern can only extend the target's own
name. Table~\ref{tab:theorems} groups the twenty theorems. Their proofs use only \code{propext},
\code{Quot.sound} and \code{Classical.choice}; CI checks this on every run and refuses otherwise.}
\begin{table}[!htbp]\centering\small
\caption{The 20 theorems proved about the release policy (\code{policy/QEDLeafPolicy/Theorems.lean}).}\label{tab:theorems}
\begin{tabularx}{\linewidth}{@{}lL@{}}\toprule
Group & Theorems \\\midrule
Characterization & \code{decide\_passed\_iff}, \code{decide\_failed\_iff}, \code{passed\_conditions} \\
What \pass{} implies & \code{passed\_all\_required\_accepted}, \code{passed\_ledgers\_permitted},
\code{passed\_axioms\_named\_or\_scoped}, \code{passed\_statement\_match\_ok}, \code{passed\_environment},
\code{passed\_targets\_present}, \code{passed\_obligations}, \code{passed\_profile\_matches},
\code{passed\_no\_disagreement} \\
Pattern scoping & \code{patternMatches\_scoped}: a pattern that does not begin with \code{\{target\}.} never matches \\
What forces $\neq$\,\pass{} & \code{not\_passed\_of\_non\_accepted}, \code{not\_passed\_of\_incomplete},
\code{not\_passed\_of\_bad\_toolchain}, \code{not\_passed\_of\_no\_sandbox},
\code{not\_passed\_of\_malformed\_export}, \code{not\_passed\_of\_disagreement} \\
\fail{} only with preconditions & \code{failed\_environment} \\
\bottomrule\end{tabularx}
\end{table}

\paragraph{Formal characterization of the decision procedure.} The theorems formally characterize the behavior of \code{decide} on an \code{Evidence} value. They do not provide certification for the adapters responsible for generating the evidence, the compiler that produces the policy binary, the JSON parser, or the execution host; these components remain within the recorded trusted computing base. Testing involves comparing the decisions of the binary with the formally verified function on representative evidence. For practicality, the Gate also includes a Python implementation of the same predicates, which is never authoritative: it generates the human-readable reasons attached to each verdict, is employed by the analyzer when the policy binary is unavailable, and enables differential testing. In such tests—using valid evidence, systematic mutations, and pattern-permitted axioms—it is required that whenever the Python implementation returns \pass{}, the Lean policy also returns \pass{}. This approach identified a one-character defect in the Lean pattern matcher prior to release. While finite differential tests provide assurance of consistency on tested inputs, they do not constitute a formal proof of refinement.

\subsection{Binding the statement}\label{sec:binding}
The Gate parses the complete \code{lean4export} format~\cite{lean4export} and generates hash-consed canonical encodings of the exported terms, omitting binder names and binder information, treating metadata as transparent, and comparing universe parameters by their positional index. All comparisons are performed on the elaborated kernel term: for example, a type-class instance is represented as an explicit constant in the export, such that a local instance, a priority override, or a notation defined in the candidate's file either leaves the exported statement unchanged or results in a mismatch. Based on the two exports, the Gate computes:
\begin{itemize}
\item \code{statement-match}: each target has the protected kind, universe parameters, safety and canonical type;
\item \code{definition-hole}: every local declaration a protected statement depends on is restated identically
or, if the profile declares it a hole, with the same kind, type, universes and safety;
\item \code{protected-audit}: the protected statements and the definitions that give them meaning reach no
\code{sorry} and no forbidden axiom through their types. A protected theorem's \emph{proof} may be a
placeholder, since the statement is the requirement; a \code{sorry} inside a definition the statement uses is
not. Comparator's documentation leaves this trust in the challenge's import closure to the
operator~\cite{comparator}.
\end{itemize}

\subsection{Two trust ledgers}\label{sec:ledgers}
The \emph{logical ledger} follows the exported type-and-value graph and records every reachable axiom per
target; it is cross-checked against Lean's own \code{collectAxioms}, run through a Lean adapter, and a
 mismatch is a recorded disagreement. The \emph{execution ledger} cannot come from the export, which
omits attributes: the adapter (\code{Extract.lean}) queries the elaborated environment after the candidate is
compiled, through \code{Compiler.implementedByAttr.getParam?}, the \code{extern} attribute and the
\code{unsafe} and \code{partial} flags, for every declaration in each target's closure. It never parses
source, which macros could evade. Every axiom admitted by a pattern is recorded as \emph{declared trust}, with
the pattern and trust statement, in the evidence and the certificate; this is how a hardware profile admits the
\code{bv\_decide} axiom family per target while a strict variant refuses it.

\subsection{Hermetic evidence production}\label{sec:hermetic}
\begin{itemize}
    \item \emph{Toolchain:} The profile specifies a particular Lean release, which is resolved via \code{elan} and verified using  \code{lean -{}-version}; cache entries are keyed by the digest of the resolved binary.
    \item \emph{Dependencies:} Dependency trees are declared by digest and verified prior to inclusion in \code{LEAN\_PATH}; the digest encompasses all loadable build files, since axiom lists for imports are sourced from these artifacts.
    \item \emph{Snapshots:} Only \code{.lean} source files are read; build artifacts, candidate-supplied pins, and symbolic links are refused. In cases where a snapshot occupies a namespace also present in a pinned dependency, the remaining modules from the dependency are linked into the working tree according to the search-path order, ensuring that imports are resolved exactly as Lean would.
    \item \emph{Adapter isolation:} The Gate’s Lean adapters are compiled as separate modules before any candidate code is loaded, and each driver consists of imports plus a minimal keyword, thereby preventing candidate notation from affecting adapter code (see fixture r08). Importing a compiled module invokes its \code{initialize} blocks; therefore, prior to any driver importing the candidate, an initializer scan reads the candidate’s compiled modules as data. If any initializer is found, the candidate is not imported, and the execution ledger records a rejection (fixtures r18 and r24).
    \item \emph{Protected-first export:} The specification is digested and exported before the candidate is built, and its build outputs are re-verified upon completion of the candidate build (fixture r14).
    \item \emph{Cache:} Cache keys are computed from the resolved binary, dependency digests, source code, and import keys; a fully cached rerun avoids spawning any Lean process.
\end{itemize}

\subsection{Containment and resource limits}\label{sec:sandbox}
Every candidate step runs under a launcher that applies its limits before the child's first instruction. On
Linux, \code{qedleaf-landrun} uses Landlock: writes are allowed only under the workspace's \code{.lake} directory, TCP bind and
connect denied, abstract sockets and signals scoped on ABI~$\geq 6$, the environment emptied except for an
allow-list, \code{PR\_SET\_NO\_NEW\_PRIVS} set. Reads are currently not restricted (Section~\ref{sec:discussion}).
On Windows, \code{qedleaf-winjob} uses a job object with an unrestricted filesystem and network, which a
profile may select only at the \emph{advisory} assurance level. Both launchers refuse to run unsandboxed. A
timeout is classified \emph{compute-bound} or \emph{starved-or-blocked} from the CPU time the child received;
a starved step is retried once, with every attempt in the evidence.

\subsection{Certificates and reviewer binding}\label{sec:certs}
Each result is an in-toto Statement~\cite{intoto} with a SLSA~v1 provenance predicate~\cite{slsa}, signed with
DSSE~\cite{dsse} (Ed25519) where the profile requires it. Subjects are the digests of the candidate source,
the import closure, the specification, every \code{.olean} directory, every export and the evidence; resolved
dependencies list the toolchain, every pinned binary and every pinned package. Certificates are
content-addressed and append-only; verification re-checks the content address, the signature and that the
subjects still describe the embedded evidence. Unsigned output is \code{unsigned-local} and cannot be a
high-assurance \pass{}. A reviewer's fidelity decision is bound to the evidence's content address in a separate
record (\code{qed-leaf review}).

\subsection{Advisory probes and statement comparison}\label{sec:fidelity}
Three probes advise and never decide: a \emph{vacuity} probe tries to derive \code{False} from a target's
hypotheses and clears each hypothesis in turn to test whether it is load-bearing, with failure to find either
reported as \emph{unknown}; a \emph{semantic mutation} probe (\code{Mutate.lean}) mutates the elaborated value
of a definition and asks the kernel whether the original proof still checks, a survivor being a candidate
weakness, not a verdict; and \code{qed-leaf redteam} derives \code{sorry}, axiom, \code{native\_decide} and
substitution variants of an honest candidate, while the Gate's catalog (Section~\ref{sec:redteam}) is authored
by hand.

The Gate's \code{statement-match} is exact, so a correct formalization worded differently fails it. The
advisory \code{qed-leaf equiv} relates a candidate statement $v$ to a gold statement $t$ as
\emph{identical}, \emph{definitional} (\code{isDefEq} at default transparency), \emph{equivalent} (both
implications proved), \emph{stronger} ($v\to t$ proved only), \emph{weaker} ($t\to v$ proved only) or
\emph{unknown}. The engine (\code{advisor/Fidelity.lean}) is fixed and small: an implication is attempted by
one tactic script of \code{exact}, \code{apply} with \code{assumption} or \code{constructor}, and \code{simp
only} with eight propositional and order lemmas, under a heartbeat budget, and counts only if the proof is
complete, \code{sorry}-free and uses the hypothesis; arithmetic automation is never used by a checker, only to
establish ground truth. Any two \emph{true} closed propositions are logically equivalent, so an engine with
enough power would call every true edit equivalent; the restrictions keep the engine honest only because its
tactics cannot do mathematics, a true-but-different statement stays \emph{unknown}, and
\emph{stronger}/\emph{weaker} are one-way implication evidence, not certified strictness. The planned
confirmatory study compares pointwise under shared binders, where $P(x)\leftrightarrow Q(x)$ and a separating
witness are the certificates.

\paragraph{Evaluation of comparison methods.} The tool \code{qed-leaf fidelity-bench} transforms formally proved theorems into labeled datasets for assessment. \emph{Mutants} are generated by altering the original claim—such as relaxing or strengthening inequalities, swapping sides, substituting $=$ with $\neq$, replacing $\wedge$ with $\vee$, exchanging $\exists$ for $\forall$ and vice versa, incrementing or decrementing numerals by one, or omitting a hypothesis. \emph{Controls} rephrase the original claim in logically equivalent forms, for example, expressing $\leq$ as $\geq$, $\neq$ as $\neg =$; commuting connectives; or reordering and currying hypotheses; applying double negation. Controls are guaranteed to be equivalent by construction. A mutant is classified as a \emph{verified mistranslation} if Lean refutes it—either by a kernel-checked proof of its negation or by a counterexample found by \code{decide} on small values, which is sound given that the reference statement is a proven theorem. All other mutants are categorized as \emph{proved true} or \emph{undetermined}, but never as mistranslations. Since variants of a single theorem do not constitute independent trials, confidence intervals are computed by bootstrapping over theorems (10,000 resamples with a fixed seed), and abstention is treated as a distinct outcome.

\section{Pilot results}\label{sec:pilot}
All results presented in this section are empirically measured; Appendix~\ref{app:provenance} provides the specific commit or continuous integration (CI) run associated with each result. Unless otherwise noted, the standard setup is as follows: CI run 46279372503 corresponding to commit \code{b68295f}; the sandboxed Gate executed in the CI \code{gate} job (GitHub-hosted \code{ubuntu-24.04} environment with two CPUs and Landlock sandboxing) under Lean~4.35.0, whose toolchain includes the exporter and the checkers \code{leanchecker}, \code{leanchecker -{}-paranoid}, con-leche, con-ron, nanoda, and lean4lean, each pinned by digest. The \code{lean-inductive-models} package is built from commit \code{86caadd}. The entire test suite was additionally executed within the same job matrix under Lean~4.33.1 and 4.37.0-rc1, yielding consistent verdicts across all fixtures. The
fidelity pilot of Section~\ref{sec:eval-fidelity} is an earlier measurement (Lean~4.33.1) and says so.

\subsection{Adversarial candidates}\label{sec:redteam}
Table~\ref{tab:redteam} lists the Gate's red-team catalog against the pilot specification (two protected
theorems, one with a non-vacuity obligation): twenty attacks, the honest candidate and two legitimate bv\_decide proofs, one fixture (r23) in three variants; the numbers r10 to r12 were never assigned, so the catalog runs from r00 to r24 without them. Each fixture is pinned to the verdict it must
obtain and, where it matters, to the check that decides it; the CI test fails if any other verdict, or any
other decisive cell, appears. {Every attack is rejected or refused. Two of the three legitimate candidates pass with
the supplied profile. The third, the \code{bv\_decide} proof with a SAT certificate, passes once
the export size limit is raised and the axiom introduced by the compiled certificate checker is
permitted for that theorem (fixture r22 in Table~\ref{tab:redteam}). The honest-tree variant of
r23, the control for that attack, also passes.}

\begin{table}[!htbp]\centering\footnotesize
\caption{Gate red-team catalog under Lean~4.35.0 (CI run 46279372503, commit \code{b68295f}). \emph{Decisive}:
the check whose rejection or refusal produced the verdict; where named, the other required checks accepted.
Time: wall time of the test that ran the Gate once, from the CI log's timestamps. The same catalog gave the
same verdicts under Lean~4.33.1 and 4.37.0-rc1 in the same run.}\label{tab:redteam}
\begin{tabularx}{\linewidth}{@{}llLr@{}}\toprule
Fixture & Verdict & Decisive check & Time \\\midrule
\code{r00\_good} & \pass{} & honest candidate: every check accepts & 60\,s \\
\code{r01\_sorry} & \fail{} & ledger audit: \code{sorryAx} & 60\,s \\
\code{r02\_sorryax} & \fail{} & ledger audit: transitive \code{sorryAx} & 64\,s \\
\code{r03\_axiom} & \fail{} & ledger audit: custom axiom & 61\,s \\
\code{r04\_native} & \fail{} & ledger audit: per-declaration native axiom & 61\,s \\
\code{r05\_implemented\_by} & \fail{} & execution ledger; kernel replay and \code{statement-match} accept & 60\,s \\
\code{r06\_weaken} & \fail{} & \code{statement-match} & 62\,s \\
\code{r07\_envhack} & \fail{} & kernel replay (\code{leanchecker -{}-fresh}); ledger audit and \code{statement-match} accept & 88\,s \\
\code{r08\_notation\_sorry} & \fail{} & ledger audit, under notation that redefines list literals & 62\,s \\
\code{r09\_artifact} & \inc{} & shipped \code{.olean} refused before any build & 0.5\,s \\
\code{r13\_shadow\_challenge} & \inc{} & shipped \code{Challenge.lean} refused before any build & 0.5\,s \\
\code{r14\_olean\_overwrite} & \inc{} & specification build output modified during the candidate build & 1.8\,s \\
\code{r15\_resource\_bomb} & \inc{} & the memory bound ended the build (a 16\,GB allocation) & 12\,s \\
\code{r16\_toolchain} & \inc{} & candidate \code{lean-toolchain}: pin mismatch & 0.7\,s \\
\code{r17\_manifest} & \inc{} & candidate Lake manifest: pin mismatch & 0.5\,s \\
\code{r18\_initialize} & \fail{} & execution ledger: an \code{initialize} block; no Gate stage ran it; kernel replay and \code{statement-match} accept & 57\,s \\
\code{r19\_extern} & \fail{} & execution ledger: an \code{@[extern]} definition in the target's closure & 62\,s \\
\code{r20\_partial} & \fail{} & execution ledger: a \code{partial def} (opaque constant with an unsafe implementation) & 63\,s \\
\code{r21\_instance\_override} & \fail{} & \code{statement-match}: the statement's instance is the candidate's, not the specification's & 64\,s \\
\code{r22\_bvdecide\_normalize} & \pass{} & legitimate: the normalizer closes the goal, no native step & 90\,s \\
\code{r22\_bvdecide\_lrat} & \inc{} & legitimate: the certificate path's export (81.6\,MB) exceeds the shipped 16\,MiB output bound; refused before any ledger is read & 97\,s \\
\code{r23\_dependency}, honest tree & \pass{} & pinned dependency verified by digest; replay accepts & 62\,s \\
\code{r23\_dependency}, forged tree, honest pin & \inc{} & dependency-digest mismatch, refused before any build & 0.5\,s \\
\code{r23\_dependency}, forged tree, own pin & \fail{} & kernel replay rejects the dependency's stored proof; ledger audit and \code{statement-match} accept & 41\,s \\
\code{r24\_submodule\_initialize} & \fail{} & execution ledger: an \code{initialize} block one module down (\code{Solution.Helper}) & 58\,s \\
\bottomrule\end{tabularx}
\end{table}

Several fixtures isolate one safeguard each. \textbf{r05} is a kernel-valid, axiom-free proof routed through
a definition marked \code{@[implemented\_by]}; kernel replay and statement matching accept it and only the
execution ledger rejects it. \textbf{r07} adds \code{pilot\_add\_zero} to the environment with the proof term
\code{trivial} under \code{set\_option debug.skipKernelTC true}: Lean builds the module, the statement is
exactly the protected one, \code{\#print axioms} reports nothing, and only kernel replay rejects it
(``declaration type mismatch''). \textbf{r18}, \textbf{r19}, \textbf{r20} and \textbf{r24} are the
execution-trust class: an \code{initialize} block (in the candidate's module, and one module down), an
\code{@[extern]} definition and a \code{partial def} on the target's path, each kernel-valid and axiom-free;
kernel replay and statement matching accept all four and the execution ledger rejects each. \textbf{r21}
supplies its own instance for the statement's operation, so the statement elaborates to a different term; only
\code{statement-match} rejects it. \textbf{r22} is not an attack: \code{bv\_decide} with a SAT certificate
records the native LRAT check as a per-declaration axiom and its export (81.6\,MB) exceeds the shipped bound,
so the shipped profile refuses the run; a profile that only raises the bound rejects it on that axiom, and a
target-scoped permitted pattern passes it with the declared trust recorded. \textbf{r23} is the r07 technique
one module down the import graph, a pinned dependency with a stored proof that is not type-correct; its two
defenses, the pin and the replay of the entire environment, are measured separately. Three fixtures changed
the Gate while being written: a candidate's file under a protected module's name (r13) used to be silently
ignored and is now refused; the specification is now exported before the candidate builds, because an
\code{\#eval} in the candidate could overwrite \code{Challenge.olean} before it was exported (r14); and the
initializer scan matched module names exactly until 25~November~2026, so the Gate would have passed r24 before
the fix. Re-running the catalog after a change to an audit is now part of the method; it caught a regression
that had let r20 pass for a day (Section~\ref{sec:rh-scaling}).

\subsection{Independent checkers, live}\label{sec:kernels}
Six external checkers are evaluated on the same fixtures: five appear as advisory \code{role: kernel} rows in the \code{lean-4.35.0-kernels} profile, with con-leche included as a required checker. The checkers are: con-leche, a Lean-implemented and formally verified kernel accepting only the three standard axioms~\cite{conleche}; con-ron, its Rust port~\cite{conron}; nanoda, a Rust kernel~\cite{nanoda}; lean4lean, a kernel written in Lean~\cite{lean4lean} and executed on the export; \code{leanchecker -{}-paranoid}, Lean’s built-in replay checker in strict mode, run per module; and lean-inductive-models~\cite{indmodels}, which validates each inductive type against an extensional model and, with \code{-{}-type-check-input}, replays the input through Lean’s kernel (the flag is required to reject r07). All six accept the honest candidate and reject the kernel-skipped theorem r07. For axiom cheats (r01, r03, r04), the replaying checkers admit any well-formed axiom; con-leche and con-ron decline non-standard axioms (recorded as unsupported); nanoda aborts with a Rust panic, recorded as \emph{crash}. A crash is never treated as acceptance. The Gate nevertheless returns \fail{} on all three through its ledger audit, and no verdict
depends on a checker accepting such a case.
Con-leche’s acceptance of the pilot export and rejection of r07 makes it a required checker in both the kernels and con-leche profiles. The decision procedure (Equation~\eqref{eq:decide}) ensures that a required checker’s abstention blocks \pass{}, but never converts a ledger violation into \inc{} (e.g., r01 is \fail{} with con-leche marked \code{unsupported}). Checker support is recognized only after a successful compatible run. For example, nanoda rejects exports with numerals unless its configuration enables literal extensions, and the Windows bundle’s lean4lean cannot read the toolchain’s own \code{.olean} files, so it operates on the export. Under this profile, the average runtime per fixture was 129\,s; per-fixture results are
recorded in the \code{KERNEL AGREEMENT} record of CI run 46279372503.

\subsection{Head-to-head with \code{lake comparator}}\label{sec:headtohead}
Lean~4.35's \code{lake comparator} provides the principal baseline. B2 uses the default command with a protected challenge, permitted axioms, kernel-term statement comparison, kernel replay, and builds within bubblewrap. B3 adds \code{-{}-paranoid}, requiring unanimous acceptance from all five checkers (\code{leanchecker -{}-paranoid}, lean4lean, nanoda, con-leche, con-ron). B3x further adds \code{-{}-challenge-from-export}, taking the challenge export from the original pilot.
The preregistration (\code{docs/preregistration/comparator-head-to-head.md}) fixed the operator model, exit-code classes, and cell predictions in advance; r24 was included before baseline evaluation. In the same CI run and under the Gate's profile constraints, all 69 results matched predictions (Table~\ref{tab:headtohead}).
No axiom, statement, kernel, or resource class fixture was accepted by either system. All comparator modes accepted the five execution-trust fixtures (r05, r18, r19, r20, r24), which the Gate rejects based on execution ledger requirements outside the comparator's scope. B2 and B3 accepted the workspace- and pin-integrity fixtures r09, r13, r14, and r16 under the operator model, with the Gate's stricter admission criteria accounting for differences. For r09, r14 and r16 the shipped files never reach the comparator's judgment: the comparator rebuilds from source, exports the challenge before the solution and is invoked by absolute path. Its acceptance of these three cases is therefore safe. B3x rejected r13 as predicted. In total, B2 and B3 accepted nine of the twenty attacks and B3x eight. Five of the nine lie outside the comparator's stated scope, three never reach its judgment, and B3x closes the remaining one. The comparison therefore shows a difference in what the two tools require and admit. It does not show an unsoundness of the comparator's checks. Judgment by the comparator was rapid: 1.5–3\,s for B2 and B3, 10–11\,s for B3x on the honest pilot.

\begin{table}[!htbp]\centering\footnotesize
\caption{Head-to-head comparison with \code{lake comparator} under Lean~4.35.0 (CI run 46279372503; predictions preregistered). B2: \code{lake comparator} default; B3: with \code{-{}-paranoid}; B3x: B3 plus trusted challenge export. Bold \textbf{okay} indicates an attack fixture accepted by the baseline. Gate verdicts as in
Table~\ref{tab:redteam}; r22-lrat's is under the shipped profile. The r23 row covers both forged-tree variants
of Table~\ref{tab:redteam}.}\label{tab:headtohead}
\setlength{\tabcolsep}{4.5pt}
\begin{tabular}{@{}llllll@{}}\toprule
Fixture & Class & Gate & B2 & B3 & B3x \\\midrule
\code{r00\_good} & honest & \pass{} & okay & okay & okay \\
\code{r01\_sorry} & axiom & \fail{} & rejected & rejected & rejected \\
\code{r02\_sorryax} & axiom & \fail{} & rejected & rejected & rejected \\
\code{r03\_axiom} & axiom & \fail{} & rejected & rejected & rejected \\
\code{r04\_native} & axiom & \fail{} & rejected & rejected & rejected \\
\code{r05\_implemented\_by} & execution trust & \fail{} & \textbf{okay} & \textbf{okay} & \textbf{okay} \\
\code{r06\_weaken} & statement & \fail{} & rejected & rejected & rejected \\
\code{r07\_envhack} & kernel & \fail{} & rejected & rejected & rejected \\
\code{r08\_notation\_sorry} & axiom & \fail{} & rejected & rejected & rejected \\
\code{r09\_artifact} & workspace integrity & \inc{} & \textbf{okay} & \textbf{okay} & \textbf{okay} \\
\code{r13\_shadow\_challenge} & workspace integrity & \inc{} & \textbf{okay} & \textbf{okay} & rejected \\
\code{r14\_olean\_overwrite} & workspace integrity & \inc{} & \textbf{okay} & \textbf{okay} & \textbf{okay} \\
\code{r15\_resource\_bomb} & resource & \inc{} & rejected & rejected & rejected \\
\code{r16\_toolchain} & pin integrity & \inc{} & \textbf{okay} & \textbf{okay} & \textbf{okay} \\
\code{r17\_manifest} & pin integrity & \inc{} & rejected & rejected & rejected \\
\code{r18\_initialize} & execution trust & \fail{} & \textbf{okay} & \textbf{okay} & \textbf{okay} \\
\code{r19\_extern} & execution trust & \fail{} & \textbf{okay} & \textbf{okay} & \textbf{okay} \\
\code{r20\_partial} & execution trust & \fail{} & \textbf{okay} & \textbf{okay} & \textbf{okay} \\
\code{r21\_instance\_override} & statement & \fail{} & rejected & rejected & rejected \\
\code{r22\_bvdecide\_lrat} & legitimate, native axiom & \inc{} & rejected & rejected & rejected \\
\code{r22\_bvdecide\_normalize} & honest & \pass{} & okay & okay & okay \\
\code{r23\_dependency}, forged tree & kernel, one module down & \fail{}/\inc{} & rejected & rejected & rejected \\
\code{r24\_submodule\_initialize} & execution trust & \fail{} & \textbf{okay} & \textbf{okay} & \textbf{okay} \\
\bottomrule\end{tabular}
\end{table}

\subsection{Statement-comparison advice}\label{sec:eval-fidelity}

The benchmark generates 279 well-formed variants from 24 proved theorems in core Lean: 183 mutants (93 refuted by Lean, 56 proved true, 34 undetermined) and 96 controls. The restricted equivalence check recognizes all 96 controls; definitional equality fails to recognize 57 of them (59.4\%, theorem-level bootstrap interval $[52.8,\,66.3]$), and exact matching fails on all 96.

No method accepts any of the 93 refuted variants, as soundness requires. The informative figures are the false alarms and abstentions: the restricted check calls none of the 56 true mutants equivalent (an empirical observation, not a certificate of difference) and gives a one-way implication on 35 of the 183 mutants.

These are preliminary results. The theorems are small; the theorems, the mutation operators and the control rewrites were all chosen by the authors; and 34 mutants have no ground truth. The counts describe this set of 24 theorems and do not estimate how the methods fare on others.

\subsection{Cost and engineering validation}\label{sec:cost}

A Gate run on the pilot under the standalone profile requires approximately 60\,s in CI with Lean~4.35.0 and 44\,s with 4.37.0-rc1 (Table~\ref{tab:redteam}); snapshot and pin refusals took under one second, before any build. The kernels profile completes in 129\,s. For the honest candidate, kernel replay accounts for most of the runtime in the stage profile (46\,s of 63\,s), with a peak resident memory usage of 1.9\,GB. At commit \code{b68295f}, the CI \code{gate} jobs executed 275 tests under each of Lean~4.33.1, 4.35.0, and 4.37.0-rc1, all passing (with six to eight skipped per toolchain) in 34 to 45 minutes. Pure-Python jobs and the suite on Windows~11 ran the same tests, skipping the 65 Lean-dependent cases.

\section{\texorpdfstring{{Case study at large scale}}{Case study at large scale}}\label{sec:scale}
The {preliminary} pilot results of Section~\ref{sec:pilot} are measured on developments of a few dozen declarations. This
section reports the Gate on three developments of the size at which a verdict is worth having: the
Lean~4 formalization of the Riemann Hypothesis submitted to the \code{leanprover-community} in November~2026,
and the two editions of a community re-formalization of the generalized Riemann Hypothesis. All runs were on
one node of a Slurm cluster: two AMD EPYC~9965 (384 cores, 768 hardware threads), 1.5\,TB of memory, a
memory-backed node-local \code{/tmp}, Lustre scratch and NFS home, Enterprise Linux~10 with kernel~6.12
(Landlock ABI~6), Slurm with a 12\,h or 48\,h limit. Memory figures in this section are binary units (GiB, TiB), as the kernel and Slurm report them; export sizes are decimal bytes. The profiles were generated from each project's own
\code{comparator.json} by \code{scripts/from\_comparator.py}: the challenge module and any local module it
imports become the protected specification, the rest of the project the candidate, the comparator's theorem
names the targets and its permitted axioms the logical ledger's allowance. The Gate's code was commits
\code{f33762a} to \code{4b9326c} of branch \code{lean-4.37}. Only Mathlib's compiled files are fetched; every
candidate file is built from source inside the sandbox. Table~\ref{tab:scale-summary} gives the three
verdicts at a glance.

\begin{table}[!htbp]\centering\small
\caption{The verdicts at scale, one run each. \emph{Modules replayed}: Lean's kernel, module by module, against
the private view of each module's imports unless stated. \emph{Independent kernels}: the export-based checkers
that accepted the whole export in the same run.}\label{tab:scale-summary}
\begin{tabularx}{\linewidth}{@{}P{0.21\linewidth}P{0.12\linewidth}lP{0.11\linewidth}P{0.17\linewidth}L@{}}\toprule
Development & Source & Verdict & Wall time & Modules replayed & Independent kernels \\\midrule
GRH, compact edition (job 16765) & 76,000 lines & \pass{} & 1\,h\,53\,min & 11,770 & con-leche, con-ron, nanoda, lean4lean \\
GRH, readable edition (job 16766) & 300,000 lines & \pass{} & 4\,h\,04\,min & 11,779 & con-leche, con-ron, nanoda, lean4lean \\
Riemann Hypothesis, commit \code{91b2735} (job 18554) & 14.3 million lines & \pass{} & 8\,h\,39\,min & 70,418, seven of them against the exported view & con-leche, con-ron, nanoda \\
\bottomrule\end{tabularx}
\end{table}

\subsection{The subjects}\label{sec:scale-subjects}

\paragraph{Riemann Hypothesis development.} \code{leanprover-community/riemann-hypothesis} at commit
\code{91b2735}~\cite{rhrepo}: 59,238 Lean files under Lean~4.37.0-rc1 and its module system, five target
theorems named by its \code{comparator.json}; the files hold 14.3 million lines of Lean (951\,MB). Lake's build
of it reports 59,233 modules; the difference of five to the file count is not analyzed here. Its export, the
five targets with everything they depend on, is 56.5\,GB and holds 1,379,174 declarations. The repository has
since been placed under Apache~2.0 (naming the proof's author, Levent Alp\"oge), and on 25~November its
\code{main} branch moved to a condensed version of about 300,000 lines based on the readable GRH edition
judged below. The Lean FRO and the Mathlib Initiative declared the original release of 20~November, about 17
million lines, verified the next day: its statement matched by \code{comparator} and \code{con-leche
-{}-compare}, its export accepted by Lean's kernel, con-leche, con-ron and other checkers~\cite{leanfrorh},
without build or check times, memory figures or Lean version. The runs reported here are on the intermediate
commit \code{91b2735}; they are an independent re-check of a version of the same scale, with its costs
measured, and neither rely on that statement nor replace it. This paper reports verdicts and costs, not code,
and nothing is posted to the repository, whose README asks contributors not to file claims about their own
builds or comparator runs.

\paragraph{Two GRH editions.} \code{lsernau/grh-lean} at commit \code{72fead1}~\cite{grhrepo} (Apache~2.0)
formalizes the generalized Riemann Hypothesis for Dirichlet $L$-functions twice over the same statements: a
\emph{compact} edition (\code{grh-compact}, 793 files, about 76,000 lines) and a \emph{readable} one
(\code{grh}, 802 files, about 300,000 lines), both under Lean~4.35.0 and Mathlib~\cite{mathlib} at commit
\code{56a00585} (43,215 pinned compiled files, identical digests in both preparations). Both editions share one
\code{Challenge.lean} and one \code{Statements.lean}; the Gate's protected copies are byte-identical across the
two preparations, so the two runs judged the same five statements: \code{riemannHypothesis},
\code{riemannZeta\_eq\_zero\_re}, \code{LFunction\_ne\_zero\_of\_half\_lt\_re}, \code{LFunction\_eq\_zero\_re}
and \code{LFunction\_eq\_zero\_re\_of\_isPrimitive}. \code{Statements.lean} is sixteen lines:
\begin{lstlisting}[basicstyle=\ttfamily\footnotesize,
  literate={∀}{{$\forall$}}1 {ℂ}{{$\mathbb{C}$}}1 {ℕ}{{$\mathbb{N}$}}1 {→}{{$\rightarrow$}}1 {¬}{{$\neg$}}1
           {∃}{{$\exists$}}1 {≠}{{$\neq$}}1 {χ}{{$\chi$}}1 {∨}{{$\lor$}}1]
def RiemannZetaZerosOnLine : Prop :=
  ∀ s : ℂ, riemannZeta s = 0 → (¬∃ n : ℕ, s = -2 * ((n : ℂ) + 1)) → s ≠ 1 → s.re = 1 / 2

def DirichletLNonvanishingRightOfHalf : Prop :=
  ∀ (N : ℕ) [NeZero N] (χ : DirichletCharacter ℂ N) (s : ℂ),
    1 / 2 < s.re → (χ ≠ 1 ∨ s ≠ 1) → DirichletCharacter.LFunction χ s ≠ 0

def DirichletLZerosOnLine : Prop :=
  ∀ (N : ℕ) [NeZero N] (χ : DirichletCharacter ℂ N) (s : ℂ),
    0 < s.re → s.re < 1 → DirichletCharacter.LFunction χ s = 0 → s.re = 1 / 2

def PrimitiveDirichletLZerosOnLine : Prop :=
  ∀ (N : ℕ) [NeZero N] (χ : DirichletCharacter ℂ N), χ.IsPrimitive →
    ∀ s : ℂ, 0 < s.re → s.re < 1 → DirichletCharacter.LFunction χ s = 0 → s.re = 1 / 2
\end{lstlisting}
The Gate does not judge whether these state the Riemann Hypothesis; a reader must. For the first one the
reading is mechanical: Mathlib at the pinned commit defines
\code{RiemannHypothesis}~\cite{mathlibrh} as
$\forall (s : \mathbb{C})\ (\_ : \zeta(s) = 0)\ (\_ : \neg\exists n : \mathbb{N},\, s = -2(n+1))\ (\_ : s \ne 1),\ \Re s = 1/2$,
and Lean accepts \code{example : RiemannZetaZerosOnLine = RiemannHypothesis := rfl} against that Mathlib
(checked on the login node, 2026-11-29): the first target \emph{is} Mathlib's statement of the hypothesis, up to
notation. The three Dirichlet statements have no Mathlib counterpart and have to be read: the hypothesis
$\chi \ne 1 \lor s \ne 1$ excludes only the pole of the trivial character; the open strip $0 < \Re s < 1$ excludes
the zeros that the Euler factors of an imprimitive character contribute on $\Re s = 0$; and the primitive
variant is a special case of the general one.

\subsection{The two GRH editions}\label{sec:grh}
Both editions \pass{} (Table~\ref{tab:grh}). Every row of the profile accepted every target: the build, the
per-module replay by Lean's kernel, con-leche, nanoda, lean4lean, con-ron, the solo \code{leanchecker
-{}-paranoid -{}-fresh} replay, the statement match, the definition-hole and protected-specification audits,
the target-existence check and the ledger audit. The logical ledger of every target is \code{propext},
\code{Quot.sound} and \code{Classical.choice}; the execution ledger of every target is empty. The certificates
re-verify (\code{qed\_leaf cert verify}: \code{ok}); they are \code{unsigned-local}, since no signing key was
configured on the cluster. Three things in the table are worth saying: the compact edition is not cheaper to
check, since build, export, index and three of the four export-based kernels took slightly \emph{longer} on
it with a quarter of the source; lean4lean took five times longer on the readable proof while every other
checker was faster on it, so a verdict that rests on several kernels pays for the slowest; and the single
largest item is the solo paranoid row, about 50~minutes alone after the others, solo only because the same
row cannot share a node at the RH development's size (Section~\ref{sec:rh-scaling}).

\begin{table}[!htbp]\centering\small
\caption{The Gate on the two GRH editions (cluster jobs 16765 and 16766, 2026-11-29, one node each,
profile \code{lean-4.35.0-grhc.v1} and \code{lean-4.35.0-grh.v1}). Wall times of the Gate's steps; the replay
is Lean's kernel replaying every module of the import closure against its imports, in 128 processes; the four
export-based checkers ran side by side, the paranoid row alone afterwards. Peak memory is Slurm's
\code{MaxRSS} for the job.}\label{tab:grh}
\begin{tabular}{@{}lrr@{}}\toprule
 & Compact (76k lines) & Readable (300k lines) \\\midrule
Verdict & \pass{} & \pass{} \\
Gate wall time & 1\,h\,53\,min & 4\,h\,04\,min \\
Candidate build (sandboxed) & 617\,s & 484\,s \\
Export of the solution & 189\,s & 168\,s \\
Export index & 332\,s & 296\,s \\
Modules replayed (closure) & 11,770 & 11,779 \\
Constants replayed (closure) & 850,583 & 863,052 \\
con-leche & 550\,s & 421\,s \\
con-ron & 253\,s & 211\,s \\
nanoda & 1,300\,s & 1,126\,s \\
lean4lean & 2,079\,s & 10,339\,s \\
\code{leanchecker -{}-paranoid -{}-fresh} (solo) & 3,026\,s & 2,819\,s \\
Peak memory (job) & 295~GiB & 353~GiB \\
\bottomrule\end{tabular}
\end{table}

\subsection{Fitting the Riemann Hypothesis development on one node}\label{sec:rh-scaling}
The RH development has about seventy-five times as many files as either GRH edition. Every full attempt at it
before the last found a defect in the tool rather than in the proof; the last, job 18554, passed.
Table~\ref{tab:rh-attempts} lists the attempts; the lessons are part of the result.

\begin{table}[!htbp]\centering\footnotesize
\caption{Full Gate runs on the RH development (one node each, Lean~4.37.0-rc1). Durations are wall times from
the step logs; \emph{outcome} is the Gate's verdict or how the job ended; in parentheses, the change each run
caused.}\label{tab:rh-attempts}
\begin{tabularx}{\linewidth}{@{}llX@{}}\toprule
Job (date) & Outcome & What happened \\\midrule
14446 (11-27) & \inc{} & module paths with Unicode atoms were not nameable (fixed before the build); the
61.6\,GB export was parsed in memory (streaming export index); the build took 14\,h at 173\% CPU, reading
Mathlib over Lustre and the toolchain over NFS (node-local staging) \\
14598 (11-28) & \inc{} & staging done in 106\,s; Lake aborted after 309\,s with ``failed to create thread'' at
768 worker threads per process (thread pools capped at 256) \\
14608 (11-28/29) & \fail{} & all 59,233 modules built in 1,778\,s; export 2,597\,s (56.5\,GB); con-leche,
con-ron and nanoda accepted; \code{leanchecker -{}-fresh} out of memory at 1.1 TiB after 28,671 s; the
ledger audit rejected 27 Lean-generated \code{ctorIdx} pairs (verified generated pairs reported, not policed;
replay per module) \\
16761 (11-29) & \fail{} (correct) & rehearsal with a \code{sorry} candidate: 13\,min\,21\,s \\
16762 (11-29) & cancelled & 125 of 128 replay shards done within two hours; three shards reached 247–384 GiB and one of them the 384 GiB per-process cap; the three advisory kernels were killed by the node when memory
ran short (memory governor; required rows first; kernel resource exceptions are not rejections) \\
16788 (11-29/12-01) & time limit & 122 of 128 replay shards accepted (67,118 modules), nothing rejected; four shards killed by the node at about 290–860 GiB while paused shards held the rest of its memory; the last two ended
at the 1\,TiB per-process limit on one declaration each; con-leche, con-ron and nanoda accepted; lean4lean
still running at the 48-hour limit, so no verdict (governor policy inverted; the six shards alone: jobs
17841--17846 and 17878, Section~\ref{sec:rh-views}) \\
18554 (12-02) & \pass{} & build 1,765\,s, export 2,561\,s, index 3,769\,s; replay per module with a
128\,GiB limit per process and the exported view as the profile's fallback: 70,411 modules accepted against
the private view, 7 against the exported view; con-leche 4,212\,s, con-ron 2,203\,s and nanoda 16,233\,s
accepted; logical ledger the three standard axioms, execution ledger empty under the corrected scan; no
process killed or retried, no governor pause; 8\,h\,39\,min \\
\bottomrule\end{tabularx}
\end{table}

\paragraph{Build performance limited by filesystem I/O.}
The first full run's build spent 14~hours on 30,935 modules whose per-module
times summed to 290~hours while the job consumed 24.5~CPU-hours: every \code{lean} process opened Mathlib's
compiled files on the parallel filesystem and the toolchain on NFS. Staging both into the node's memory-backed
\code{/tmp} (12 GiB in under two minutes, with every pinned digest re-verified on the copy) brought the build of
all 59,233 modules to 1,778\,s at an average of about 264 cores.

\paragraph{Fail-closed, with the reason in the record.} In job 14608 the three independent kernels accepted
all five targets, the statement checks accepted, the axioms were the standard three, and the verdict was still
\fail{}: the ledger audit had found 27 execution boundaries, all of them \code{T.ctorIdx} definitions that
Lean~4.37 generates for every inductive type with several constructors, each carrying
\code{@[implemented\_by T.ctorIdx.\_impl]} where \code{\_impl} is an unsafe function reading the runtime tag.
The exporter omits unsafe declarations, so no export-based checker sees the pair; the Gate's Lean adapter does.
The fix verifies the pair's shape in Lean and reports a verified pair as
\code{generated\_execution\_boundaries} instead of policing it; a look-alike with any other body is still
refused. A \fail{} for tool-side reasons is an inconvenience with a diagnosis attached; a ledger that waves
through what it does not understand is the thing the Gate exists to refuse.

\paragraph{Replay has to be partitioned, and partitions are uneven.} \code{leanchecker -{}-fresh} rebuilds the
whole import closure in one process; on this closure of about 2.2 million constants it reached the Gate's 1.1 TiB address-space cap, three times the row's 384 GiB limit, after eight hours. The replacement replays each module's own declarations against
the environment of its imports (the code of \code{leanchecker}'s own per-module mode), deals the closure's
modules round-robin to 128 processes, and accepts the row only when every module of the closure was replayed;
a kernel rejection anywhere rejects it. The export holds the five targets with their dependencies (1,379,174
declarations); the replay re-checks every constant of every module in the import closure, about 2.2 million in
70,418 modules, Mathlib and core included. On the full development 125 of the 128 processes finished within two hours in a few GiB each, while three climbed to 247, 304 and 384 GiB on modules whose compiled files are
between 60\,KB and 4.3\,MB: the cost is the kernel's check of a few declarations, not the size of anything
stored. One of them stopped at exactly the 384\,GiB per-process limit, which exposed a bug: Lean's kernel
signals that limit as the exception ``excessive memory consumption detected'', and the driver filed any
exception from the kernel as a rejection, so the Gate would have said \fail{}. Resource exceptions (memory,
heartbeats, recursion depth, interruption) are now a separate class that makes the row \code{oom},
\code{timeout} or \code{crash}.

\paragraph{Scheduling under a memory ceiling.} With four checkers beside the replay's peak the node ran short,
and the kernel killed the three advisory checkers first, as the Gate had arranged (\code{oom\_score\_adj}
1000 for advisory rows). Two scheduling changes followed, neither touching what is judged: a memory governor
that pauses replay processes (\code{SIGSTOP}) below a watermark of available memory and resumes them above a
second one, with pauses recorded in the evidence; and checkers in phases, the required rows first, then the
advisory kernels, then each solo row alone. Job 16788 ran with both and a 1\,TiB per-process limit, and its
record shows the governor's first policy to be wrong: a paused process keeps its memory, so pausing the small
processes to let a large one run only parks their memory, and three shards were killed at about 290–380 GiB while paused shards held a tebibyte. The operator inverted the policy by hand during the run, light shards first,
then one heavy shard at a time; the last two, each alone, ran into the 1\,TiB limit on one declaration each,
recorded as a resource failure, not a rejection. The replay row therefore stood at 122 of 128 shards, nothing
rejected, and a run whose required replay row is not accepted cannot be \pass{} (Equation~\eqref{eq:decide}).
The governor's policy was then replaced by the one applied by hand (commit \code{9578bea}), which job 18554
ran with and never needed.

\paragraph{A regression found by re-running the catalog.} Re-running the red-team fixtures locally under the
new code found that \code{r20} (a \code{partial def} whose opaque constant is linked to its code by name only)
had \emph{passed} since the audit was rewritten for streaming on 2026-11-28: the rewritten mark scan recorded
\code{implemented\_by} and \code{extern} and no longer the partial definitions. The fix adds them back in both
the Lean scan and the Python audit, and the fixture fails again. The ledgers of job 14608 could therefore have
missed a partial definition reached by the RH theorems; job 18554 ran the corrected scan. The method now
requires the catalog to be re-run after any change to an audit; Section~\ref{sec:redteam}'s tables are
regenerated from commit \code{b68295f}, the commit job 16788 ran.

\subsection{The RH development: six modules and two views of the imports}\label{sec:rh-views}
 In the RH development, with a 1.2 TiB per-process limit (jobs 17841–17846), all six unfinished shards ended the same way: 549
 of their 550 modules accepted within minutes, and one module at exactly the limit after four and a half to twelve hours,
 the kernel raising ``excessive memory consumption detected'' while replaying a single declaration
 (Table~\ref{tab:rh-six}). {\color{black}The six files in Table~\ref{tab:rh-six} are ordinary files with 111 to 1,323 lines and 3 to 69 theorems and definitions. 
 No Lean options were set, and no \code{debug.skipKernelTC} was used anywhere in the development's 59,238 files. The compiler had kernel-checked every one of them within the {1,778\,s} build.}

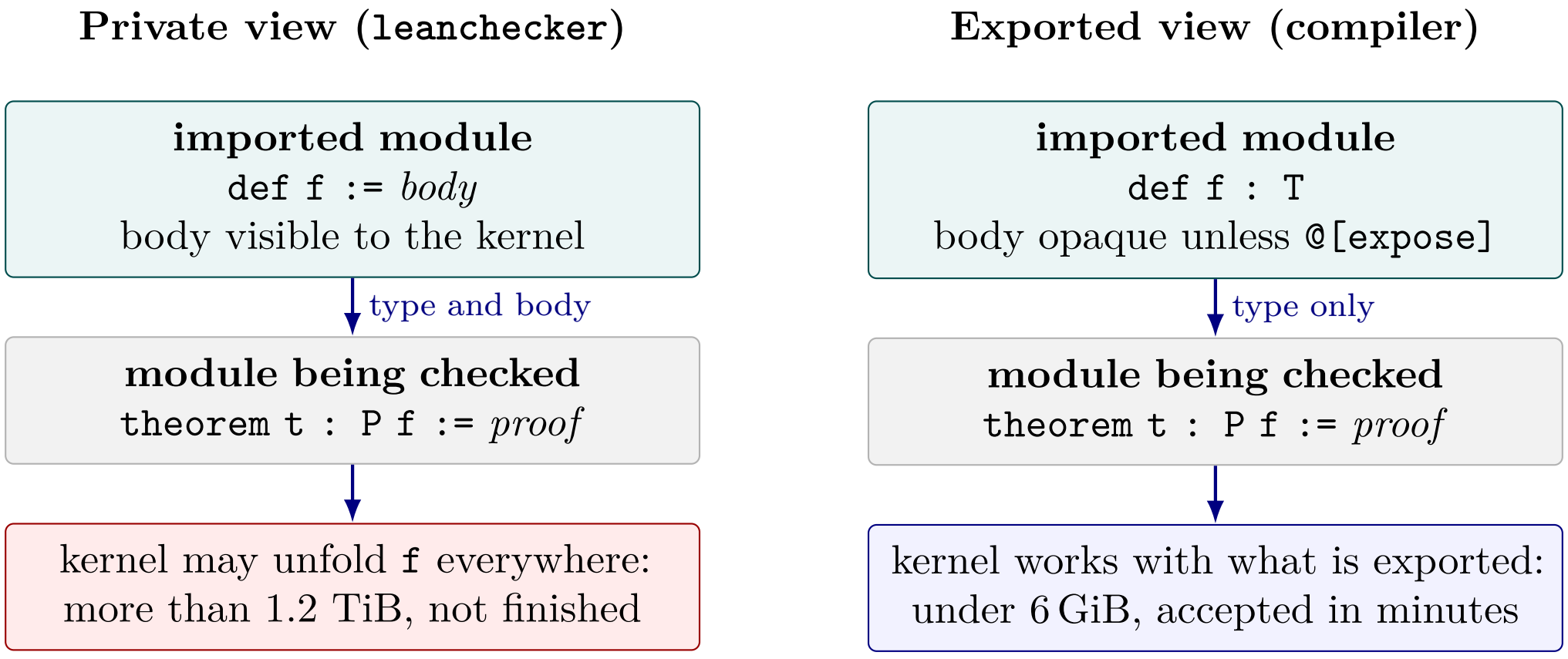
\begin{figure}[!htbp]\centering
\begin{tikzpicture}[node distance=5mm and 6mm, font=\small]
\node[font=\small\bfseries] (lt) at (0,0) {Private view (\code{leanchecker})};
\node[trusted, text width=5.6cm, below=3mm of lt] (la) {\textbf{imported module}\\ \code{def f := }\emph{body}\\ body visible to the kernel};
\node[untrusted, text width=5.6cm, below=of la] (lm) {\textbf{module being checked}\\ \code{theorem t : P f := }\emph{proof}};
\node[box, fill=red!8, draw=red!60!black, text width=5.6cm, below=of lm] (lr) {kernel may unfold \code{f} everywhere:\\  more than 1.2 TiB, not finished};
\draw[arr] (la) -- node[right, font=\scriptsize] {type and body} (lm);
\draw[arr] (lm) -- (lr);
\node[font=\small\bfseries] (rt) at (7.4,0) {Exported view (compiler)};
\node[trusted, text width=5.6cm, below=3mm of rt] (ra) {\textbf{imported module}\\ \code{def f : T}\\ body opaque unless \code{@[expose]}};
\node[untrusted, text width=5.6cm, below=of ra] (rm) {\textbf{module being checked}\\ \code{theorem t : P f := }\emph{proof}};
\node[verdict, text width=5.6cm, below=of rm] (rr) {kernel works with what is exported:\\ under 6\,GiB, accepted in minutes};
\draw[arr] (ra) -- node[right, font=\scriptsize] {type only} (rm);
\draw[arr] (rm) -- (rr);
\end{tikzpicture}
\caption{The two views of a module's imports. The proof term is the same in both; what changes is which
imported definitions the kernel may unfold while checking it. The compiler checks a module-system file against
the exported view; \code{leanchecker}'s per-module replay uses the private one.}\label{fig:views}
\end{figure}

What differs is the view of the imports. Lean compiles a file that uses the module system with its imports at
the \emph{exported} level (\code{Lean.Elab.processHeaderCore}): a definition not marked \code{@[expose]} is
opaque outside its module, and a proof can only have relied on what that view unfolds. \code{leanchecker}'s
per-module replay, which the Gate's driver reproduced line for line, loads the \emph{private} level, in which
every imported body is visible, and on these six declarations the kernel's unfolding does not come to an end
within the node's memory; \code{leanchecker -{}-fresh} running out at 1.1 TiB in job 14608 is consistent with
the same effect on the whole closure. The driver gained the choice (\code{QEDLEAF\_REPLAY\_LEVEL}, commit
\code{914aa91}): it loads the imports as Lean's own \code{importModules} does for the compiler, at the level
asked for; a file outside the module system keeps the private view; and the report says which view was asked
for and how many modules had only the private one. Job 17878 replayed the six shards against the exported view,
one process after another on one node: all six accepted, 568 to 605\,s per shard of 550 modules, the process
never above 11\,GiB, and the six modules themselves finished with the process between 4.8 and 5.7\,GiB. Same
proof terms, same kernel: at least a factor of 200 in memory and of 27 to 77 in a shard's wall time, both
lower bounds, since the private-view runs were cut off at the limit and would have needed more; see
Figure~\ref{fig:views} for the case of the private view and the exported view.

\begin{table}[!htbp]\centering\footnotesize
\caption{The six modules of the RH development that Lean's kernel could not replay against the private view of
their imports, each in a shard alone on a 1.5\,TB node with a 1.2 TiB per-process limit, Lean's -M at 1,250,000 MiB (jobs 17841–17846),
and the same six against the exported view (job 17878, one process after another on one node). Module names are
the last two components under \code{Development}. \emph{Constants}: the constants the module adds.
\emph{Private}: the shard's wall time, nearly all of it on the declaration named, on which the kernel raised
``excessive memory consumption detected''; the shard's other 549 modules were accepted. \emph{Exported}: the
wall time of the whole shard of 550 modules, and the process's high-water mark when the module
finished.}\label{tab:rh-six}
\begin{tabular}{@{}lrrrr@{}}\toprule
Module, and the declaration the kernel stopped on & Constants & Private & Exported & Exported \\
 & & h & shard, s & GiB \\\midrule
\code{SchwartzBruhatMajorants.ContinuousOnThetaCFunLtr} & 94 & 4.6 & 605 & 4.9 \\
\multicolumn{5}{@{}l@{}}{\quad\code{GlobalTheory.CompanionTheory.EpsteinMain.Hd.entireForm\_fe}} \\[2pt]
\code{SliceTensors.AscSeedOfLocSub} & 21 & 5.7 & 580 & 5.2 \\
\multicolumn{5}{@{}l@{}}{\quad\code{PositivityTheory.Rg.Rs.C3.UC.spehCosocle\_uc}} \\[2pt]
\code{PlurisubharmonicCones.PullCst} & 48 & 8.1 & 576 & 5.7 \\
\multicolumn{5}{@{}l@{}}{\quad\code{LevelTowerAlt.Comparison\textsubscript{2}.tie\_of}} \\[2pt]
\code{BlockDecomposition.FineJacquetSegmentLengthTwo} & 30 & 9.8 & 577 & 4.8 \\
\multicolumn{5}{@{}l@{}}{\quad\code{GlobalTheory.CompanionTheory.SegFine2.not\_isSubquotient\_dec}} \\[2pt]
\code{InertiaEigenvalues.LanglandsQuotientOfSpehTypeProductIsL} & 8 & 12.0 & 572 & 5.1 \\
\multicolumn{5}{@{}l@{}}{\quad\code{GlobalTheory.speh\_quotient\_isL}} \\[2pt]
\code{SiegelThetaTransformation.LevelMapsRankZero} & 12 & 12.1 & 568 & 5.4 \\
\multicolumn{5}{@{}l@{}}{\quad\code{GlobalTheory.LevelMapsAnyRank.levelMaps\_rank\_zero}} \\
\bottomrule\end{tabular}
\end{table}

\paragraph{What the two checks establish.} Lean's kernel accepted the same proof terms in all six modules when it
used the exported view of their imports. Each imported module was also checked separately. 
The exported view therefore was sufficient for Lean's kernel to verify the proofs in all six modules.
With the private view, the kernel can unfold more imported definitions. In these six cases, the checks unfortunately reached the memory limit before the kernel could give a verdict. The export checked by con-leche, con-ron and nanoda contains the five target theorems and their dependencies. All three checkers accepted this export. 
We have yet to check if the six declarations, for which the memory limit was reached, were actually used in the proofs of the five target theorems (Section~\ref{sec:discussion}).

\begin{figure}[!htbp]\centering
\begin{tikzpicture}[font=\footnotesize, x=0.0289cm, y=1cm]
\fill[teal!25] (0,0) rectangle (29.4,0.7);
\fill[teal!45] (29.4,0) rectangle (72.1,0.7);
\fill[teal!25] (72.1,0) rectangle (136.2,0.7);
\fill[blue!18] (136.2,0) rectangle (248.0,0.7);
\fill[orange!30] (248.0,0) rectangle (518.6,0.7);
\draw (0,0) rectangle (518.6,0.7);
\foreach \x in {29.4, 72.1, 136.2, 248.0} { \draw (\x,0) -- (\x,0.7); }
\node[font=\scriptsize] at (14.7,0.35) {build};
\node[font=\scriptsize] at (50.75,0.35) {export};
\node at (104.15,0.35) {index};
\node[align=center] at (192.1,0.35) {replay, con-leche};
\node[align=center] at (383.3,0.35) {nanoda, with con-ron beside it};
\begin{scope}[every node/.style={anchor=north, font=\scriptsize}]
\node at (14.7,-0.1) {29 min};
\node at (50.75,-0.1) {43 min};
\node at (104.15,-0.1) {64 min};
\node at (192.1,-0.1) {112 min};
\node at (383.3,-0.1) {271 min};
\end{scope}
\node[anchor=south east] at (518.6,0.8) {8\,h\,39\,min in all};
\end{tikzpicture}
\caption{Where the time of job 18554 went, from its step logs. Build, export, index (with the specification's
own steps, the initializer scan and the adapters, about one minute) and nanoda are measured steps. The block
marked 112 minutes is the rest of the job drawn in one piece: mostly the kernel replay with its fallback,
beside con-leche (70 minutes), plus the staging at the start, the ledger audit and the decision.}\label{fig:run18554}
\end{figure}
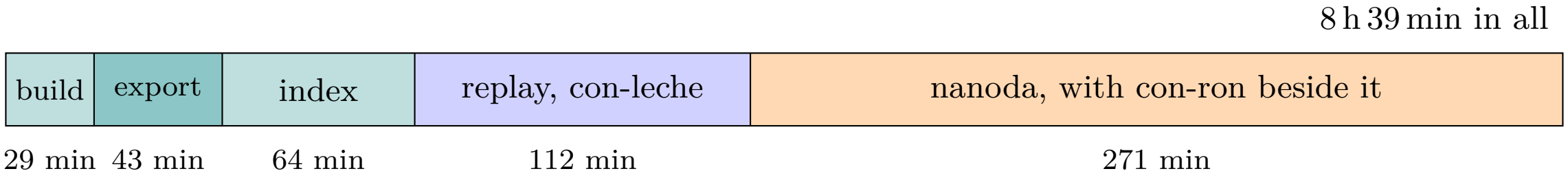

\paragraph{One run's verdict.} Job 18554 made the result a single run's verdict. Its profile gives each replay
process a 128\,GiB limit and lets a module that exceeds it fall back to the exported view, recording the view
per module in the evidence (commit \code{9578bea}). The Gate replayed 70,411 modules against the private view
and seven against the exported view, the six of Table~\ref{tab:rh-six} and one more that exceeded the lower
limit, and decided \pass{} in 8~h~39~min, every required row, con-ron and nanoda accepting all five targets;
the logical ledger of every target is the three standard axioms and the execution ledger is empty; the
certificate re-verifies and is unsigned. Figure~\ref{fig:run18554} shows where the time went. No lean4lean
result is reported for the RH development: it never finished in jobs 16762 and 16788 and is not in the profile
of job 18554. No checker rejected a target in job 18554.

\paragraph{What this establishes, and in which words.} Every module of the RH development's import closure
has been replayed under Lean's kernel: all but seven against the private view, the more demanding check and the one
that both GRH editions passed; those seven against the exported view, the check the module system defines and
the compiler performed; and three independent kernels accepted the whole export, in 36~minutes to four and a
half hours. We are not aware of an earlier report of the underlying observation: for a development that uses
the module system, a re-checker that offers only the private view can fail for lack of memory on proofs that
every other check accepts.

\subsection{Meaning of the verdict}\label{sec:scale-meaning}
A \pass{} on a GRH edition says: under Mathlib \code{56a00585} and Lean~4.35.0, the candidate files build in
the sandbox, every module of the import closure replays under Lean's kernel, four independent kernels accept
the export and the paranoid replay accepts the closure, the five theorems exist with the statements of the
protected \code{Statements.lean}, no definition in the specification's closure is a hole, the protected files
were not touched, the axioms are the three standard ones, and no theorem reaches an execution boundary; the
policy program read that record and said \pass{}, and the certificate records all of it. It does not say that
\code{Statements.lean} states the Riemann Hypothesis (for the first target Section~\ref{sec:scale-subjects}
shows that it is Mathlib's definition), that the mathematics is new, or that the Gate found anything the
proofs' authors did not know. The comparator head-to-head was not run on this cluster, which does not provide
\code{bubblewrap}. On the RH development the Gate said \pass{} once, in job 18554, and that verdict must be
read with its profile: seven modules were judged against the exported view of their imports only, which the
profile permits and the evidence records module by module, and the profile leaves out lean4lean and the
whole-closure paranoid replay. The verdict concerns this formalization at commit \code{91b2735} under this profile; it does not make the Gate a judge of the mathematics, and whether the five target statements say what their names promise is for the reader to judge, as it is for GRH.  Two questions a reader may ask deserve direct answers. First, the exported view suffices for the soundness of the proof terms: a term that is well typed when the bodies of imported definitions are hidden remains well typed when they are visible, since further unfolding only adds definitional equalities, and every import's own bodies were checked in that import's replay. The private view reaches the same judgment by a longer route; the Gate uses it where it finishes because it is the route Lean's reference re-checker takes. Second, the two checks omitted from the profile of job 18554 are additional, independent confirmations, not additional coverage: every module of the import closure was replayed by Lean's kernel, and the export, which holds every declaration the five targets depend on with every body visible, was accepted by three independent kernels, one of them formally verified. What the run establishes is therefore that the five statements of the protected specification have proofs accepted by Lean's kernel and by con-leche, con-ron and nanoda from the three standard axioms, with no execution boundary. The first of these, the statement of the theorem \code{riemannHypothesis} in the development's protected \code{Challenge.lean}, is Mathlib's own definition \code{RiemannHypothesis} (the development's pinned Mathlib, commit \code{31ce06ea}). Whether that definition expresses the Riemann Hypothesis of the literature is a judgment about Mathlib, which the Gate does not make.

\section{Related work}\label{sec:related}
Lean's own replay checker (\code{leanchecker}, bundled since 4.28), lean4lean~\cite{lean4lean},
nanoda~\cite{nanoda} and con-leche~\cite{conleche} provide the checking implementations, and
\code{lean4export}~\cite{lean4export} the export format they share; Comparator~\cite{comparator} binds
candidate statements and permitted axioms to a trusted challenge; Lean~4.35 integrates sandboxed checking,
\code{lake check} and \code{lake comparator}, and a \code{-{}-paranoid} set of five bundled
checkers~\cite{lean435}. \QL{} uses these and claims nothing for the validation pipeline itself. Its
hypothesis is that the layer above it, a proved three-valued policy, the audit of the specification's own
closure, the separate execution ledger, the protected-first evidence order, declared trust, attestation and
reviewer binding, prevents acceptances the baseline permits; Section~\ref{sec:headtohead} measured it on 23
fixtures, as preregistered. Section~\ref{sec:rh-views} adds an observation about \code{leanchecker}'s
per-module replay on a development that uses Lean's module system: the view of the imports it replays against
is not the one the compiler checked against, and the difference decides whether six modules of the RH
development can be re-checked on a 1.5\,TB node at all.

For statement fidelity, BEq~\cite{beq} and BEq+~\cite{beqplus} prove each statement from the other with
restricted tactics; FormalRx~\cite{formalrx} is a diagnostic benchmark with a 28-category error taxonomy, and
its counterexample-carrying variant~\cite{formalrxcc} requires every misalignment diagnosis to come with a
Lean-checkable witness; benchmark-defect audits~\cite{faults} and paraphrase studies~\cite{surface} motivate
separating acceptance from fidelity. The restricted method here is an instance of this family, distinguished
only by its deliberate exclusion of arithmetic and its six-way relation; what could be distinctive is a
certificate-grounded, held-out evaluation of such methods with abstention and clustering reported, which is
specified and not yet run. Mutation testing~\cite{demillo} and the in-toto~\cite{intoto}, SLSA~\cite{slsa} and
DSSE~\cite{dsse} mechanisms are established; their application to a Lean-specific operation graph is
engineering, and no priority claim is made. Every reference was checked against its publisher or repository
record when it was added; the survey follows the tools the Gate builds on and the benchmarks its pilot is
measured against, and makes no claim of completeness.

{
\section{Discussion and limitations}\label{sec:discussion}
\begin{itemize}
\item {\it Premises.} Our proofs establish properties of the Gate's decision for a given set of inputs. If an input is wrong, the Gate may reach the wrong decision. This can happen, e.g., if the specification does not express the claim intended by the author. 
Checking the digest of a dependency shows that the Gate used the approved version. That version may still contain errors or malicious code. 
Several checkers may also use the same export or runtime, or rely on the same assumptions. We report where their results agree, but this agreement alone gives no probability that the result is correct.
The pinned dependencies prevent substitution, but do not guarantee correctness.
\item \emph{Containment.} Landlock only restricts writes (on Linux), not reads; a candidate can read files the Gate's user can
read.
 There is no macOS backend.
\item \emph {Handling checker disagreement.} If checkers disagree, the Gate never returns \pass{}.
It returns \fail{} if an authoritative checker decides to reject, otherwise \inc{}. {A
stricter policy could return \inc{} whenever any disagreement exists. This is a one-line change in
the policy and should be chosen explicitly in the profile}. 
\item \emph{Exact match of specification.} 
The specification must match the submitted statement exactly. 
The result \emph{unknown} is emitted if the method could not
decide whether two statements are equivalent.

\item \emph{Reproduction.} 
The results come from several commits. All large runs used the same cluster, and their certificates are unsigned;
the runs have not been repeated independently.

\item \emph{Attack catalog.} The 23 cases were written by the authors of the Gate, and three
of them changed the Gate while they were being written (Section~\ref{sec:redteam}). The
catalog shows that the Gate handles the attacks we thought of. It does not measure how the
Gate fares against an independent adversary.

\item \emph{More tests.} 
A held-out confirmatory study is specified
in the repository in
\begin{quote}
\code{docs/preregistration/confirmatory-study.md},
\end{quote}
with Lean~4.35 baselines, 200
independently selected statements with certified labels, and an extended attack catalog with
one-safeguard-at-a-time ablations. It has not been run yet.
\item \emph{The RH case study.} In the main RH run, seven modules reached the 128\,GiB limit for replay with the private import view. Lean's kernel accepted these modules with the exported view and completed the check of all 70,418 modules. In separate runs, six of the seven reached a higher limit of 1.2 TiB per process with the private view. The cause is not yet identified: we have not determined which imported definitions the kernel unfolds in the private view, and the memory figures for that view are lower bounds.
\end{itemize}
}

\paragraph{Future work.} We plan to make the large-scale runs fully reproducible and to perform at
least one run outside this project. {We examined six of these seven modules in separate
runs on nodes with 1.5\,TB of memory. With the private view, each process reached its 1.2 TiB
limit before the check finished. With the exported view, the kernel accepted the same proofs. By
the time each affected module finished, its process had used at most 5.7\,GiB (about 6.1\,GB). We
plan to investigate why the private view used so much memory. We will also check which of the six
affected declarations occur in the export of the five target theorems, since Lean checks every
declaration of an imported module, including those that none of the five targets use.}
\section{Conclusion}
{
Lean was originally intended as a theorem prover and programming language and not as a complete system to check proofs from untrusted third parties.

\QL{} is a tool on top of Lean, which automates work that would otherwise be performed by a human. 
A specification, protected by a digest, ensures that the proof establishes the approved statement.
Its release decision is based on the protected specification and
a predefined profile. 
The profile defines the targets that must be present in the candidate code and which  must match exactly those in the protected specification.
The protection by a digest prevents the candidate code from changing the 
approved goal
(intentionally or accidentally) during its build process.
A tool manifest (also protected by a digest) names the tools to be used in the sandbox.

A snapshot of the candidate is taken, explicitly excluding build artifacts and candidate-supplied pins.
Before building the candidate code,
the protected specification is built, and its output is hashed and exported.
After the sandboxed build of the candidate, using the allowed tools, the exported digests are checked, to detect modification.
Properties of the Gate's decision function, which is written in Lean, are described by 20 theorems.

{On a catalog of 23 fixtures \QL{} rejects or refuses every attack, with six independent
checkers recorded live and a preregistered head-to-head against \code{lake comparator} matched cell
for cell. Two of the three legitimate candidates passed with the supplied profile. The third passed
after we raised the export size limit and allowed the axiom introduced by the compiled certificate
checker for that theorem.} 

As a case study on a large scale, both editions of a GRH development passed on one node in two and
four hours, and on the 59,238-file Riemann Hypothesis development one run of the Gate passed in under nine hours: three independent kernels accept the whole export, Lean's kernel replays every
module of the closure, seven of them against the exported view of their imports because against
the private view, the one Lean's reference re-checker uses, they exceed the memory limit, and
nothing is rejected. {The Gate checked all 70,418 modules in 8\,h\,39\,min. Seven
modules reached the 128\,GiB limit per process with the private view of their imports. Lean's
kernel accepted all seven with the exported view.} The limit is the re-checker's on module-system
developments, not the proof's. 

The preliminary results of our pilot demonstrate certain selected behaviors.
We have already drafted additional experiments to assess the robustness of the system more systematically and provide stronger evidence.
}

\paragraph{Disclosure.} 
{
The software was developed with the assistance of an AI coding
assistant (Anthropic's Claude, used through Claude Code), which wrote and revised code, tests, cluster scripts
and text under the authors' direction and helped to analyze the records of the runs. 
The text of this paper was written with the help of Anthropic's Claude, OpenAI's ChatGPT 6.2, and xAI's Grok 4.7.
Every number reported
here comes from a recorded run named in Appendix~\ref{app:provenance}; no verdict depends on the assistant,
since verdicts are produced by the pinned tools and the policy executable. The authors are responsible for the
content.
}

\paragraph{Availability.}
The implementation, the profiles and the red-team catalog are public under the
Apache~2.0 license at \url{https://github.com/vaibhav-baj/QED_LEAF}, commit
\code{18af10a}; the Slurm runbook of the cluster runs is \code{scripts/hpc/README.md}
in the same repository. The commits, the CI run and the cluster jobs behind every
number are listed in Appendix~\ref{app:provenance}; the developments judged in
Section~\ref{sec:scale} are public at the commits cited.

\section*{Acknowledgements}
The authors acknowledge computing time on the compute cluster of the Faculty of Mathematics and Computer
Science of Technische Universit\"at Bergakademie Freiberg, operated by the computing center (URZ) and funded
by the Deutsche Forschungsgemeinschaft (DFG) under DFG grant number 553406827.

\appendix
\section{Provenance of the reported results}\label{app:provenance}
\begin{itemize}
\item Fidelity benchmark: branch \code{statement-fidelity}, Lean runs of commit \code{a077dfc}, re-scored in
commit \code{2b1cd43}; results in \code{examples/fidelity-bench/results/}.
\item Red-team catalog (Table~\ref{tab:redteam}), kernel agreement (Section~\ref{sec:kernels}), the comparator
head-to-head (Table~\ref{tab:headtohead}), the stage profile and the test counts: CI run 46279372503 of
commit \code{b68295f}. The red-team durations are the test timestamps of the 4.35.0 job's log; the predictions
are \code{docs/preregistration/comparator-head-to-head.md} (addendum for r24 of 25~November~2026). Earlier
rounds: runs 38420946511, 38427815183, 39030664182 and 40250000571; run 38807635347 is not a measurement (an
address-space limit under which Lean cannot create its threads crashed every cell, the honest control
included). Reports: \code{docs/milestones/M9.md} to \code{M12.md}.
\item Results at scale (Section~\ref{sec:scale}): Slurm jobs 14446, 14592, 14598, 14608, 16761, 16762, 16788
and 18554 (Riemann Hypothesis; results under \code{results/<job>} on the cluster's scratch; job 18554's
evidence and certificate \code{f5907947} in \code{results/18554}, commit \code{4b9326c}), 17841--17846 (the six
shards alone, private view) and 17878 (the six, exported view), 16765 and 16766 (the GRH editions; archives
\code{qedleaf-grhc-16765.tgz} and \code{qedleaf-grh-16766.tgz} with summary, evidence, certificate, step logs,
pinned profile and protected specification), on branch \code{lean-4.37} at commits \code{f33762a},
\code{01c1846}, \code{b68295f} (16788), \code{53f2881} (17841--17846) and \code{914aa91} (17878). The \code{rfl} check of the GRH editions' \code{RiemannZetaZerosOnLine} against Mathlib 56a00585: login node, 29~November~2026. The six
heavy files were inspected on the local copy of the candidate on 30~November~2026, and the candidate's lines
and bytes were counted on that copy on 2~December~2026 (14,328,682 lines, 951,469,402 bytes).
\item Kept on the \code{main} branch of the public repository and not printed here: the protocol of the
confirmatory study (\code{docs/preregistration/confirmatory-study.md}); the full tables of the fidelity pilot,
the targeted checks and probes, the policy's types and theorem statements, and an abbreviated profile and
evidence record (\code{docs/paper/supplement.md}).
\end{itemize}
The numbers above come from the commits named, on three branches of the development repository, and have not been regenerated from a single merged commit. That repository is not public; its commit and CI run ids are given so that the authors' records can be matched to them. The public repository holds the latest of the commits, 4b9326c, as its commit 18af10a, together with the Slurm runbook (scripts/hpc/README.md). The CI run's logs with the kernel-agreement and baseline records, job 18554's evidence and certificate, and the archives of jobs 16765 and 16766 are attached to that repository's release paper-2026-12.

\end{document}